\documentclass[twocolumn,floatfix,superscriptaddress,nofootinbib,prl]{revtex4-2}

\usepackage{amsmath,amssymb,bm}
\usepackage{graphicx}
\usepackage{booktabs}
\usepackage[colorlinks=true,linktocpage=true,linkcolor=blue,citecolor=blue,allcolors=blue]{hyperref}

\newcommand{\mean}[1]{\langle #1 \rangle}

\begin{document}

\title{Two-wave dynamical survival of quark-gluon plasma electric-charge fluctuations in (3+1)D relativistic hydrodynamics}

\author{Oleh Savchuk}\thanks{Corresponding author}
\email{savchuk@frib.msu.edu}
\affiliation{International Research Laboratory on Nuclear Physics and Astrophysics, Michigan State University and CNRS, East Lansing, MI 48824, USA}

\date{\today}

\begin{abstract}
Event-by-event net-electric-charge fluctuations quantified by $D(\Delta\eta) = 4\kappa_2[Q^{\mathrm{acc}}]/\mean{N_{\mathrm{ch}}^{\mathrm{acc}}}$ are investigated dynamically in (3+1)D causal relativistic viscous hydrodynamics coupled to causal Cattaneo charge diffusion and lattice Quantum Chromodynamics (lQCD) susceptibilities. Although the local normalized charge susceptibility $\omega_{\mathrm{lQCD}}(T)$ rises smoothly to the hadronic baseline near particlization, $1/\tau^2$ Milne geometric dilution collapses the late-time longitudinal diffusion horizon, trapping crossover balancing pairs inside the acceptance window so early fractional-charge quark-gluon plasma suppression survives dynamically without chemical freeze-out of $\chi_2^Q(T)$. Comparison with ALICE $\sqrt{s_{NN}} = 2.76\ \mathrm{TeV}$ $\mathrm{PbPb}$ data favors QGP electric diffusivity $2\pi T D_Q = 2.3^{+0.7}_{-0.6}$, consistent with lQCD, and yields parameter-free predictions for LHC Run~2.
\end{abstract}

\maketitle

\paragraph{\bf Introduction.}
Event-by-event fluctuations of conserved electric charge were proposed more than two decades ago as a direct signature of deconfinement in ultrarelativistic nuclear collisions~\cite{Asakawa:2000wh,Jeon:2000wg}. Because quarks carry fractional electric charges ($q_u = +2/3$, $q_{d,s} = -1/3$) whereas hadrons carry integer unit charges, the $D$-measure of net-charge variance $Q = N_+ - N_-$ normalized by charged multiplicity $N_{\mathrm{ch}} = N_+ + N_-$,
\begin{equation}
    D(\Delta\eta) = 4\,\frac{\kappa_2[Q^{\mathrm{acc}}]}{\mean{N_{\mathrm{ch}}^{\mathrm{acc}}}}, \label{eq:D_def}
\end{equation}
is strongly suppressed in a grand-canonical quark-gluon plasma ($D_{\mathrm{QGP}} \approx 1$) relative to an uncorrelated pion gas ($D_\pi = 4$) or a hadron resonance gas ($D_{\mathrm{HG}} \approx 3$ after neutral resonance decays)~\cite{Jeon:2000wg}, and is directly related to the acceptance integral of the charge balance function~\cite{Bass:2000az,Jeon:2001ue}. Experimental measurements at RHIC and by the ALICE Collaboration in $\sqrt{s_{NN}} = 2.76\ \mathrm{TeV}$ $\mathrm{PbPb}$ collisions~\cite{ALICE:2012xnj} found intermediate values $D^{\mathrm{corr}}(\Delta\eta = 1.6) = 2.30 \pm 0.21$ whose interpretation remained inconclusive due to the interplay of exact charge conservation, diffusive broadening, collective radial flow, and finite transverse-momentum cuts.

Recently, Parra \emph{et al.}~\cite{Parra:2025prl} formulated a two-point spatial-rapidity density correlator~\cite{Vovchenko:2024pvk} incorporating resonance decays, blast-wave kinematic cuts, and a Gaussian local charge-conservation kernel of effective volume fraction $V_c/V_{\mathrm{tot}}$, finding that a static QGP susceptibility $\omega_{\mathrm{QGP}} = 0.36$ describes the ALICE data for almost any conservation range whereas a static hadron gas ($\omega_{\mathrm{HG}} = 1.1$) requires very short-range conservation. That static result raises a central dynamical puzzle: in first-principles $(2+1)$-flavor lattice QCD (lQCD), the deconfinement transition at zero baryon chemical potential is a smooth crossover across which the normalized electric-charge susceptibility rises continuously from $\omega \approx 0.43$ at $T \gtrsim 300\ \mathrm{MeV}$ to the hadron-gas value $\omega \approx 1.0\text{--}1.1$ at particlization $T \approx 140\text{--}155\ \mathrm{MeV}$~\cite{Borsanyi:2011sw,Borsanyi:2013bia}. Why, then, should final-state hadrons exhibit QGP-suppressed net-charge variance without postulating an ad-hoc early freeze-out of $\chi_2^Q(T)$?

In this Letter, we resolve this puzzle dynamically by coupling causal second-order electric-charge diffusion to full (3+1)D causal viscous hydrodynamics constrained by lQCD susceptibilities. Extending Pratt's two-wave charge-correlation and diffusion mechanism---originally developed for differential hadron balance functions~\cite{Bass:2000az,Pratt:2012dz,Pratt:2017oyf,Pratt:2019pnd,Pratt:2021balance,Savchuk:2023prc}---to event-by-event net-charge fluctuations $D(\Delta\eta)$ via a deterministic spectral backward-adjoint solver, we demonstrate that local charge susceptibility remains in full thermodynamic equilibrium all the way to hadronization, yet geometric $1/\tau^2$ longitudinal dilution in Milne coordinates traps the late crossover hadronization wave inside the experimental pseudorapidity window so that only the early deconfined quark wave survives in $D(\Delta\eta)$.

\begin{figure*}[t]
    \centering
    \includegraphics[width=0.88\textwidth]{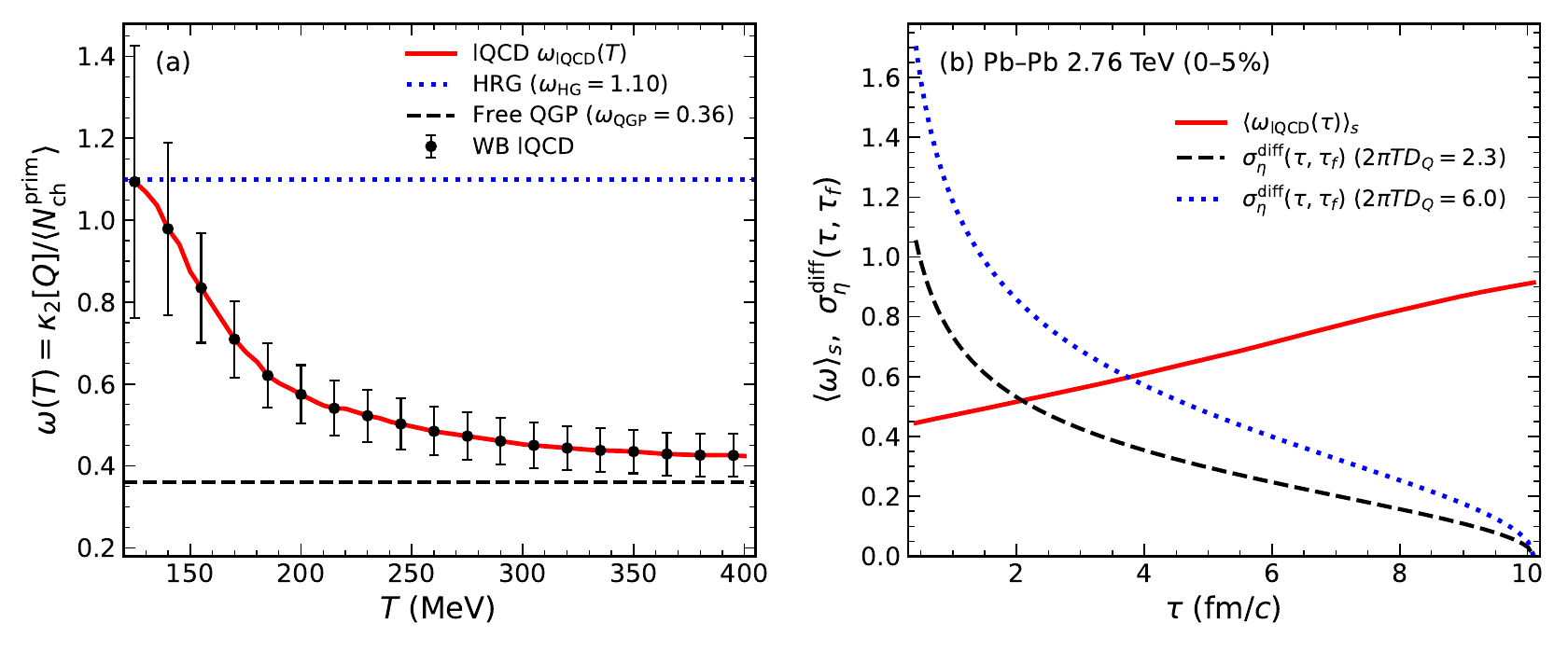}
    \caption{Normalized primordial electric-charge variance $\omega(T) = \kappa_2[Q]/\mean{N_{\mathrm{ch}}^{\mathrm{prim}}}$ from Wuppertal--Budapest $(2+1)$-flavor lQCD~\cite{Borsanyi:2011sw,Borsanyi:2013bia} compared with the hadron resonance gas ($\omega_{\mathrm{HG}} = 1.10$) and free massless QGP ($\omega_{\mathrm{QGP}} = 0.36$) baselines (a), and proper-time evolution of the entropy-weighted fireball susceptibility $\mean{\omega_{\mathrm{lQCD}}(\tau)}_s$ alongside the remaining Milne longitudinal diffusion horizon $\sigma_\eta^{\mathrm{diff}}(\tau,\tau_f)$ in $0\text{--}5\%$ $\mathrm{PbPb}$ collisions at $\sqrt{s_{NN}} = 2.76\ \mathrm{TeV}$ for $2\pi T D_Q = 2.3$ versus $6.0$ (b).}
    \label{fig:two_wave}
\end{figure*}

\paragraph{\bf Causal Charge Diffusion and Two-Wave Evolution.}
We evolve the background energy-momentum tensor $T^{\mu\nu} = \epsilon u^\mu u^\nu + (p+\Pi)\Delta^{\mu\nu} + \pi^{\mu\nu}$ of central $\mathrm{PbPb}$ collisions in Milne coordinates $x^\mu = (\tau,x,y,\eta_s)$ ($\sqrt{-g} = \tau$) using causal Israel-Stewart hydrodynamics~\cite{Israel:1979wp,Denicol:2012cn} with a $(2+1)$-flavor lQCD crossover equation of state~\cite{Bazavov:2014pvz}, calibrated shear and bulk viscosities $\eta_s/s = 0.24$, $\tau_\pi = 2.6\,\eta_s/(sT)$, and $\zeta/s_{\max} = 0.042$ from $\tau_0 = 0.42\ \mathrm{fm}/c$ to particlization at $\tau_f = 10.1\ \mathrm{fm}/c$ ($\sqrt{s_{NN}} = 2.76\ \mathrm{TeV}$, $dN_{\mathrm{ch}}/d\eta = 1602$) and $\tau_f = 10.8\ \mathrm{fm}/c$ ($\sqrt{s_{NN}} = 5.02\ \mathrm{TeV}$, $dN_{\mathrm{ch}}/d\eta = 1943$)~\cite{Savchuk:2024g2}. On this expanding (3+1)D background, fluctuations of the conserved electric four-current $J_Q^\mu = n_Q u^\mu + j_Q^\mu$ ($u_\mu j_Q^\mu = 0$) obey current conservation $D_\mu J_Q^\mu = 0$ coupled to the causal Cattaneo--Israel-Stewart relaxation equation~\cite{Israel:1979wp,Kapusta:2014dja}
\begin{equation}
    \tau_Q \Delta^\mu_{\ \nu} u^\lambda D_\lambda j_Q^\nu + j_Q^\mu = -\kappa_Q \Delta^{\mu\nu}\partial_\nu\!\left(\frac{\mu_Q}{T}\right) + \xi_Q^\mu, \label{eq:cattaneo}
\end{equation}
where $\delta(\mu_Q/T) = \delta n_Q / \chi_2^Q(T)$, $\kappa_Q = D_Q \chi_2^Q(T)$ is the charge conductivity, $D_Q$ is the electric charge diffusivity parameterized by dimensionless $2\pi T D_Q$, $\tau_Q = 2 D_Q$ enforces causal front speed $v_{\mathrm{front}}^2 = D_Q/\tau_Q = 1/2 < 1$, and $\xi_Q^\mu$ is thermal white noise fixed by the fluctuation-dissipation theorem.

Following Refs.~\cite{Pratt:2012dz,Pratt:2017oyf,Savchuk:2023prc,Parra:2025prl}, we relate the local equilibrium electric-charge susceptibility $\chi_2^Q(T)$ to entropy density $s(T)$ through the normalized primordial variance
\begin{equation}
    \omega(T) \equiv \frac{\kappa_2[Q]}{\mean{N_{\mathrm{ch}}^{\mathrm{prim}}}} = \frac{\chi_2^Q(T)}{s(T)}\,\frac{S}{\mean{N_{\mathrm{ch}}}}\,\gamma_Q, \label{eq:omega_T}
\end{equation}
where $\gamma_Q = \mean{N_{\mathrm{ch}}}/\mean{N_{\mathrm{ch}}^{\mathrm{prim}}} \simeq 1.67$ accounts for charged-track multiplication from neutral resonance decays (such as $\rho^0 \to \pi^+\pi^-$) that conserve net charge, and our (3+1)D viscous evolution yields $S/\mean{N_{\mathrm{ch}}} = 6.84$, consistent with $6.7 \pm 0.8$ extracted at the LHC~\cite{Hanus:2019fnc}. As shown in Fig.~\ref{fig:two_wave}(a), Wuppertal--Budapest $(2+1)$-flavor lQCD data~\cite{Borsanyi:2011sw,Borsanyi:2013bia} interpolate smoothly from $\omega \approx 0.42$ at $T = 400\ \mathrm{MeV}$ (near the free massless $u,d,s$ limit $\omega_{\mathrm{QGP}} = 0.36$) to $\omega \approx 0.98\text{--}1.09$ at $T = 125\text{--}140\ \mathrm{MeV}$ (matching $\omega_{\mathrm{HG}} \simeq 1.10$).

In Pratt's two-point correlation formalism~\cite{Pratt:2012dz,Pratt:2017oyf,Savchuk:2023prc}, the equal-time covariance of comoving net-charge density $\mathcal{Q}(\tau,\mathbf{x}) = \tau J_Q^{\hat{\tau}}$ separates into a singular local grand-canonical term $X_Q(\tau,\mathbf{x}) = \tau\gamma\chi_2^Q(T)$ and a smooth balancing correlation,
\begin{equation}
    \mathcal{C}_2^Q(\mathbf{x}_1,\mathbf{x}_2;\tau) = X_Q(\tau,\mathbf{x}_1)\,\delta^{(3)}(\mathbf{x}_1-\mathbf{x}_2) + C'_{QQ}(\mathbf{x}_1,\mathbf{x}_2;\tau), \label{eq:C2Q_split}
\end{equation}
obeying exact global charge conservation $\int d^3x_2\,\mathcal{C}_2^Q(\mathbf{x}_1,\mathbf{x}_2;\tau) = 0$. Denoting the retarded (3+1)D causal diffusion Green's function by $\mathbf{G}_Q(\tau_f,\tau)$, any change of the comoving susceptibility along the flow sources a balancing pair wave so that at $\tau_f$,
\begin{align}
    &C'_{QQ}(\mathbf{x}_1,\mathbf{x}_2;\tau_f) = \int d^3x'\,d^3x''\,G_{QQ}(\mathbf{x}_1,\mathbf{x}';\tau_f,\tau_0) \nonumber\\
    &\qquad \times G_{QQ}(\mathbf{x}_2,\mathbf{x}'';\tau_f,\tau_0)\,C_{QQ}^0(\mathbf{x}',\mathbf{x}'';\tau_0) \nonumber\\
    &\quad - \int_{\tau_0}^{\tau_f}\!d\tau \int d^3x'\,G_{QQ}(\mathbf{x}_1,\mathbf{x}';\tau_f,\tau)\,G_{QQ}(\mathbf{x}_2,\mathbf{x}';\tau_f,\tau)\,\dot{X}_Q(\tau,\mathbf{x}'), \label{eq:Cprime_QQ}
\end{align}
where $\dot{X}_Q = \partial_\tau X_Q + \partial_i(\tilde{v}^i X_Q)$ [$\tilde{\mathbf{v}} = (v_x,v_y,v_\eta/\tau)$] and $C_{QQ}^0(\tau_0)$ is a Sinkhorn-balanced Gaussian initial conservation kernel of longitudinal width $\sigma_{0Q}^\eta$ satisfying $\int d^3x_2\,C_{QQ}^0(\mathbf{x}_1,\mathbf{x}_2;\tau_0) = -X_Q(\tau_0,\mathbf{x}_1)$ identically. Both the formal proof that Eq.~\eqref{eq:Cprime_QQ} equals the stochastic Kapusta--FDT Cattaneo integral and our spectral backward-adjoint solver are detailed in the Supplemental Material~\cite{SuppMat}.

Figure~\ref{fig:two_wave}(b) reveals the dynamical origin of the two-wave survival mechanism in $0\text{--}5\%$ $\mathrm{PbPb}$ collisions at $\sqrt{s_{NN}} = 2.76\ \mathrm{TeV}$. At hydrodynamization $\tau_0 = 0.42\ \mathrm{fm}/c$, the entropy-weighted fireball susceptibility starts in the fractional-charge QGP regime, $\mean{\omega_{\mathrm{lQCD}}(\tau_0)}_s = 0.445$, where the remaining Milne longitudinal diffusion horizon $\sigma_\eta^{\mathrm{diff}}(\tau,\tau_f) = [2\int_\tau^{\tau_f} d\tau'\,D_Q(\tau')/\tau'^2]^{1/2}$ is broad ($\sigma_\eta^{\mathrm{diff}}(\tau_0,\tau_f) = 1.06$ at $2\pi T D_Q = 2.3$), allowing initial quark-antiquark balancing pairs to separate beyond experimental midrapidity cuts. Conversely, the subsequent crossover rise $\Delta\mean{\omega}_s \approx +0.47$ (to $\mean{\omega_{\mathrm{lQCD}}(\tau_f)}_s = 0.914$) occurs predominantly at late proper times $\tau \gtrsim 4\text{--}10\ \mathrm{fm}/c$, where $1/\tau^2$ geometric dilution has collapsed the remaining longitudinal diffusion horizon below $\sigma_\eta^{\mathrm{diff}}(5\ \mathrm{fm}/c,\tau_f) = 0.30$. Because $\dot{X}_Q > 0$ enters Eq.~\eqref{eq:Cprime_QQ} with a \emph{minus} sign, every unit of local hadronic susceptibility growth $+\Delta X_Q$ is accompanied by a tightly localized negative balancing pair wave $-\Delta X_Q$ that remains trapped inside $|\tilde{\eta}| < \tilde{\eta}_{\mathrm{cut}}$ and cancels out of $\kappa_2[Q^{\mathrm{acc}}]$, unless $2\pi T D_Q$ is unusually large [dotted curve in Fig.~\ref{fig:two_wave}(b)].

To compare directly with experiment, each fluid cell on the effective constant-$\tau_f$ particlization surface ($\mean{T_{\mathrm{chem}}}_s = 146\ \mathrm{MeV}$) emits charged hadrons via Cooper-Frye particlization~\cite{Cooper:1974mv} followed by adiabatic hadronic cooling to ALICE kinetic freeze-out temperatures ($T_{\mathrm{kin}} = 95\ \mathrm{MeV}$ at $2.76\ \mathrm{TeV}$ and $90\ \mathrm{MeV}$ at $5.02\ \mathrm{TeV}$, boosting $\mean{\beta_\perp}$ to $0.66$)~\cite{ALICE:2013mez,ALICE:2019hno,Parra:2025prl}. Denoting by $p_{\mathrm{acc}}(\mathbf{x}) \in [0,1]$ the single-track probability to fall within $p_T^{\min} < p_T < p_T^{\max}$ and $|\tilde{\eta}| < \tilde{\eta}_{\mathrm{cut}}$ ($\Delta\eta = 2\tilde{\eta}_{\mathrm{cut}}$), binomial acceptance folding~\cite{Jeon:2001ue,Vovchenko:2024pvk,Parra:2025prl} gives
\begin{align}
    \kappa_2[Q^{\mathrm{acc}}] &= \int d^3x\,\tau_f\bar{n}_{\mathrm{ch}}(\mathbf{x})\,p_{\mathrm{acc}}(\mathbf{x})\big[1 - p_{\mathrm{acc}}(\mathbf{x})\big] \nonumber\\
    &\quad + \int d^3x_1\,d^3x_2\,p_{\mathrm{acc}}(\mathbf{x}_1)\,\mathcal{C}_2^Q(\mathbf{x}_1,\mathbf{x}_2;\tau_f)\,p_{\mathrm{acc}}(\mathbf{x}_2), \label{eq:k2_acc}
\end{align}
which vanishes identically in $4\pi$ acceptance ($p_{\mathrm{acc}} \equiv 1$), approaches the Poisson limit $D \to 4$ as $\Delta\eta \to 0$, and reduces to Eq.~(6) of Ref.~\cite{Parra:2025prl} when $\chi_2^Q$ and $C'_{QQ}$ are held static.

This two-wave mechanism motivates a compact two-Gaussian analytic generalization of Ref.~\cite{Parra:2025prl} in which equilibration seeded in the quark gas contributes a wide Gaussian balancing wave of weight $\omega_1 = \omega_{\mathrm{QGP}}$ and rapidity width $\sigma_1$, while crossover growth to the hadron resonance gas contributes a second, narrower Gaussian wave of weight $\omega_2 = \omega_{\mathrm{HG}} - \omega_{\mathrm{QGP}}$ and width $\sigma_2 \ll \sigma_1$ (so the local freeze-out susceptibility equals $\omega_1 + \omega_2 = \omega_{\mathrm{HG}}$):
\begin{align}
    D_{\mathrm{2G}} &= 4\Bigg\{1 - \left(1 - \frac{\omega_{\mathrm{HG}}}{\gamma_Q}\right)\frac{\mean{p^2}}{\mean{p}} - \frac{\omega_{\mathrm{QGP}}}{\gamma_Q}\,\frac{\mean{p_1 p_2}_{\sigma_1}}{\mean{p}} \nonumber\\
    &\qquad\quad - \frac{\omega_{\mathrm{HG}} - \omega_{\mathrm{QGP}}}{\gamma_Q}\,\frac{\mean{p_1 p_2}_{\sigma_2}}{\mean{p}}\Bigg\}. \label{eq:D_2gauss}
\end{align}
For $\Delta\eta \gg \sigma_2$, $\mean{p_1 p_2}_{\sigma_2} \to \mean{p^2}$ cancels $\omega_{\mathrm{HG}}$ analytically in favor of $\omega_{\mathrm{QGP}}$, whereas for narrow windows $\Delta\eta \lesssim \sigma_2$ the detector partially resolves the narrow HRG wave ($\mean{p_1 p_2}_{\sigma_2} < \mean{p^2}$), softening the small-$\Delta\eta$ slope relative to a single static QGP Gaussian.

\begin{figure*}[t]
    \centering
    \includegraphics[width=0.88\textwidth]{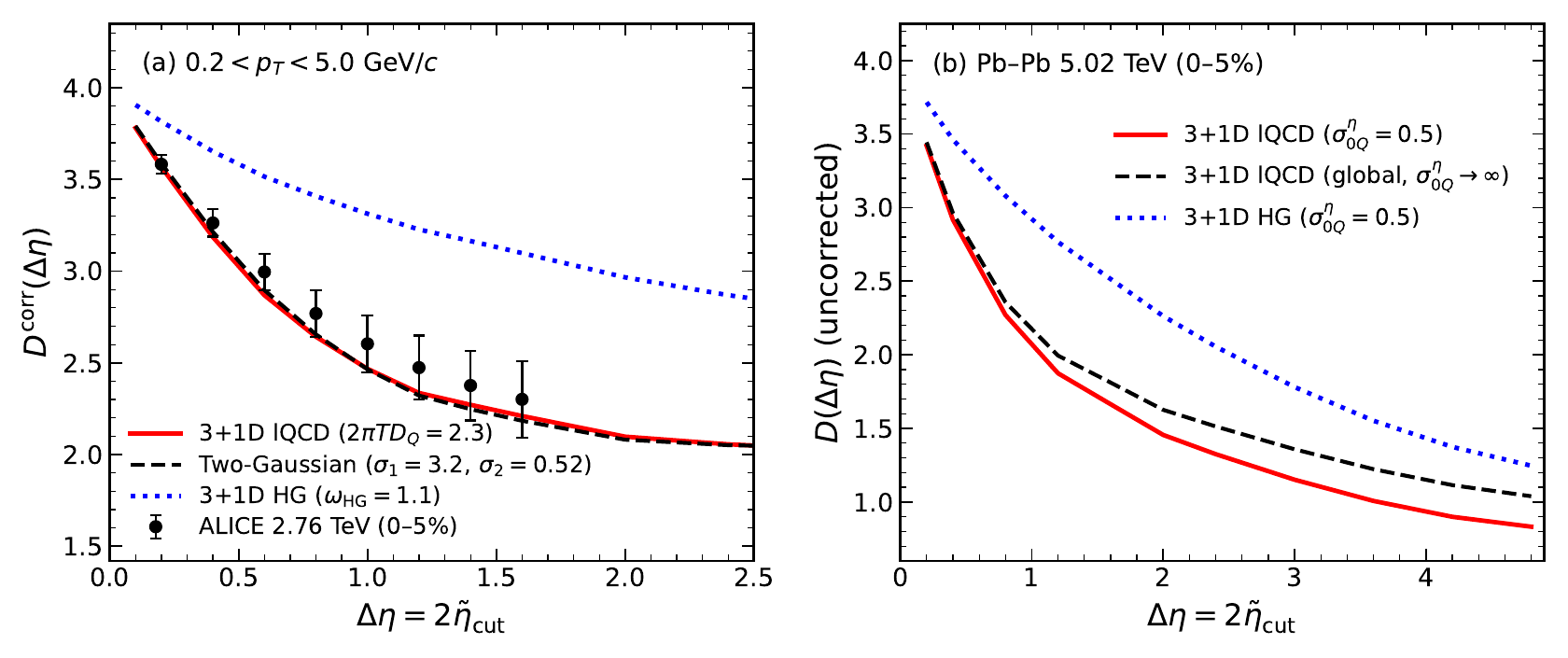}
    \caption{Global-conservation-corrected $D^{\mathrm{corr}}(\Delta\eta)$ ($0.2 < p_T < 5.0\ \mathrm{GeV}/c$) in $0\text{--}5\%$ $\mathrm{PbPb}$ collisions at $\sqrt{s_{NN}} = 2.76\ \mathrm{TeV}$ compared against ALICE measurements~\cite{ALICE:2012xnj} for dynamic (3+1)D lQCD evolution ($2\pi T D_Q = 2.3$), the analytic two-Gaussian approximation [Eq.~\eqref{eq:D_2gauss}, $\omega_{\mathrm{QGP}} = 0.42$, $\omega_{\mathrm{HG}} = 1.10$, $\sigma_1 = 3.2$, $\sigma_2 = 0.52$], and (3+1)D hadron-gas evolution ($\omega_{\mathrm{HG}} = 1.1$) (a), and uncorrected $D(\Delta\eta)$ predictions for $0\text{--}5\%$ $\mathrm{PbPb}$ at $\sqrt{s_{NN}} = 5.02\ \mathrm{TeV}$ comparing local ($\sigma_{0Q}^\eta = 0.5$) and global ($\sigma_{0Q}^\eta \to \infty$) initial charge conservation in lQCD against hadron gas (b).}
    \label{fig:d_measure_alice}
\end{figure*}

\paragraph{\bf Comparison with ALICE Data and Run 2 Predictions.}
The ALICE Collaboration reported net-charge fluctuations in $0\text{--}5\%$ central $\mathrm{PbPb}$ collisions at $\sqrt{s_{NN}} = 2.76\ \mathrm{TeV}$ for $0.2 < p_T < 5.0\ \mathrm{GeV}/c$ and $0.2 \le \Delta\eta \le 1.6$ using the global-conservation-corrected observable $D^{\mathrm{corr}} = (D' + D'')/2$, where $D' = D + 4\mean{p}$ and $D'' = D/(1 - \mean{p})$ with $\mean{p} = \mean{N_{\mathrm{ch}}^{\mathrm{acc}}}/\mean{N_{\mathrm{ch}}^{\mathrm{tot}}}$~\cite{ALICE:2012xnj}. Applying the identical $\mean{p}$-correction ($\mean{p} = 0.019\text{--}0.153$ across $0.2 \le \Delta\eta \le 1.6$), Fig.~\ref{fig:d_measure_alice}(a) confronts our (3+1)D dynamical calculations with the ALICE dataset. Dynamic (3+1)D lQCD evolution with realistic strongly coupled QGP charge diffusivity $2\pi T D_Q = 2.3$ and local pre-equilibrium pairing $\sigma_{0Q}^\eta = 0.50$ (solid red curve) threads through all eight experimental points with $\chi^2/N_{\mathrm{dof}} = 0.70$ [$D^{\mathrm{corr}}(0.2, 1.0, 1.6) = (3.57, 2.47, 2.21)$ versus ALICE $(3.58 \pm 0.05,\, 2.60 \pm 0.15,\, 2.30 \pm 0.21)$], improving to $\chi^2/N_{\mathrm{dof}} = 0.12$ [$D^{\mathrm{corr}}(1.6) = 2.36$] for global initial conservation ($\sigma_{0Q}^\eta \to \infty$). Remarkably, the two-Gaussian formula~\eqref{eq:D_2gauss} with physical endpoints $\omega_{\mathrm{QGP}} = 0.42$, $\omega_{\mathrm{HG}} = 1.10$, wide quark-gas width $\sigma_1 = 3.17$ (stretched by longitudinal hydrodynamic flow), and narrow HRG width $\sigma_2 = 0.52$ [dashed black curve in Fig.~\ref{fig:d_measure_alice}(a)] reproduces the full (3+1)D hydrodynamic trajectory to within $\le 0.029$ across $0.1 \le \Delta\eta \le 4.0$ ($\chi^2/N_{\mathrm{dof}} = 0.57$), whereas a single static QGP Gaussian ($\omega = 0.36$) drops too steeply at small $\Delta\eta$ ($\chi^2/N_{\mathrm{dof}} = 10.3$).

By contrast, doubling the diffusivity in (3+1)D lQCD toward weakly coupled values ($2\pi T D_Q = 4.0$) allows late crossover balancing pairs to diffuse out of $|\tilde{\eta}| < \tilde{\eta}_{\mathrm{cut}}$, eroding the QGP suppression and overshooting the data [$D^{\mathrm{corr}}(1.6) = 2.77$, $\chi^2/N_{\mathrm{dof}} = 5.37$; reaching $3.62$ at $2\pi T D_Q = 6.0$]. Evolving a pure hadron-gas susceptibility $\omega(T) \equiv \omega_{\mathrm{HG}} = 1.1$ on the exact same (3+1)D hydrodynamic background at $2\pi T D_Q = 2.3$ [dotted blue curve in Fig.~\ref{fig:d_measure_alice}(a)] likewise overshoots the ALICE measurement across all windows even when tight initial local conservation $\sigma_{0Q}^\eta = 0.50$ is enforced [$D^{\mathrm{corr}}(1.6) = 3.10$, $\chi^2/N_{\mathrm{dof}} = 21.4$; global initial conservation yields $3.46$, $\chi^2/N_{\mathrm{dof}} = 37.4$], because early $1/\tau^2$ Milne diffusion inevitably broadens $\sigma_{0Q}^\eta = 0.50$ to $\sigma_\eta \gtrsim 1.1$ by freeze-out.

For upcoming high-precision LHC Run~2 measurements in $0\text{--}5\%$ $\mathrm{PbPb}$ collisions at $\sqrt{s_{NN}} = 5.02\ \mathrm{TeV}$, Fig.~\ref{fig:d_measure_alice}(b) shows predictions for the \emph{uncorrected} $D(\Delta\eta)$ ($0.2 < p_T < 5.0\ \mathrm{GeV}/c$) over an extended pseudorapidity range $0.2 \le \Delta\eta \le 4.8$, avoiding the systematic uncertainty between $D'$ and $D''$~\cite{Parra:2025prl}. Dynamically confirming the static insight of Ref.~\cite{Parra:2025prl}, the (3+1)D lQCD curve is remarkably insensitive to the initial pre-equilibrium conservation range---varying $\sigma_{0Q}^\eta$ from $0.50$ (solid red) to $\infty$ (dashed black) shifts $D(\Delta\eta)$ by $\le 0.19$ across the entire $0.2 \le \Delta\eta \le 4.8$ span---while remaining separated by $0.7\text{--}0.9$ units below the (3+1)D hadron-gas trajectory (dotted blue) throughout $1.0 \le \Delta\eta \le 3.0$.

\begin{figure*}[t]
    \centering
    \includegraphics[width=0.88\textwidth]{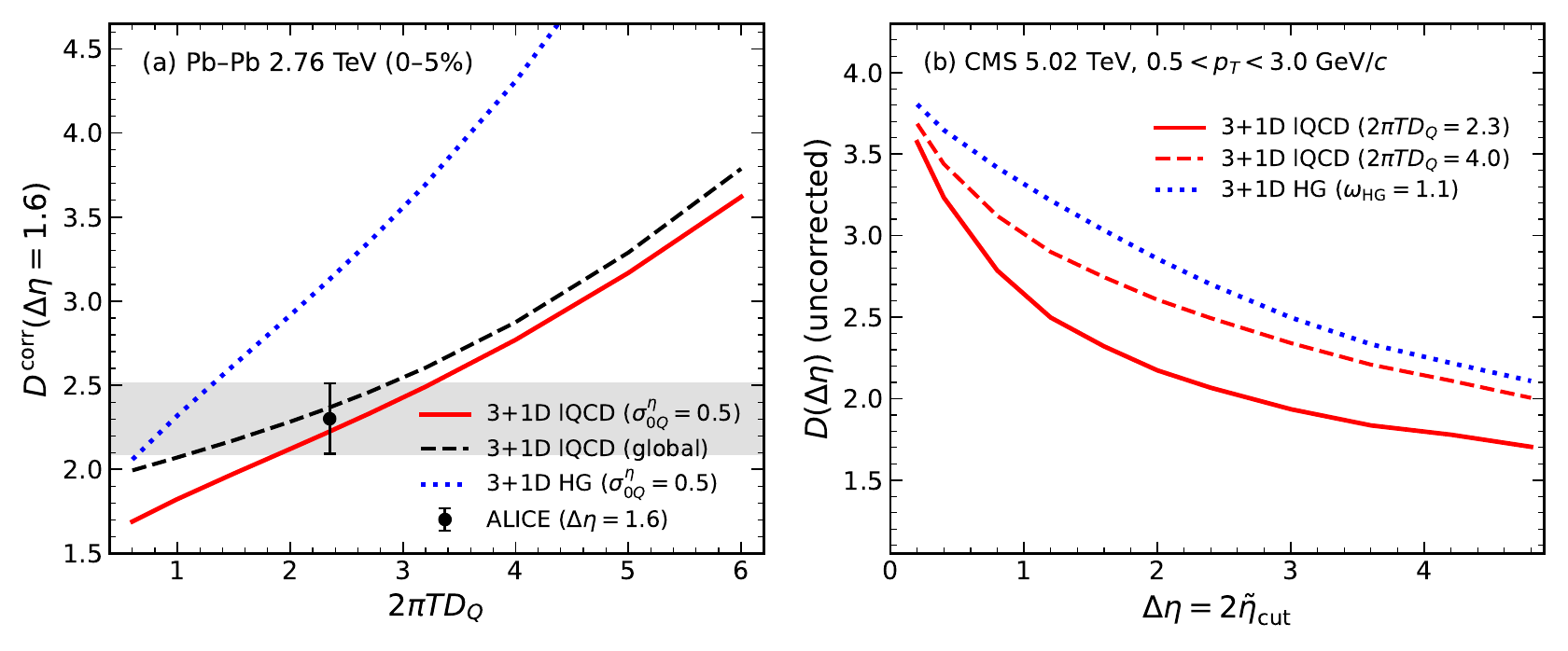}
    \caption{Dependence of $D^{\mathrm{corr}}(\Delta\eta = 1.6)$ in $0\text{--}5\%$ $\mathrm{PbPb}$ collisions at $\sqrt{s_{NN}} = 2.76\ \mathrm{TeV}$ on dimensionless electric charge diffusivity $2\pi T D_Q$ compared with the ALICE $1\sigma$ band $2.30 \pm 0.21$~\cite{ALICE:2012xnj} for (3+1)D lQCD (local $\sigma_{0Q}^\eta = 0.5$ and global) versus hadron gas (a), and uncorrected $D(\Delta\eta)$ predictions for CMS Run~2 kinematics ($0.5 < p_T < 3.0\ \mathrm{GeV}/c$, $\Delta\eta \le 4.8$) at $\sqrt{s_{NN}} = 5.02\ \mathrm{TeV}$ (b).}
    \label{fig:diffusivity_cms}
\end{figure*}

\paragraph{\bf Constraining QGP Electric Diffusivity.}
Because the two-wave cancellation between $+\Delta X_Q$ and its late crossover balancing wave depends monotonically on how far charge diffuses during $\tau \sim 4\text{--}10\ \mathrm{fm}/c$, experimental $D(\Delta\eta)$ data directly constrain the QGP electric charge diffusivity $2\pi T D_Q$. Scanning $2\pi T D_Q \in [0.6, 6.0]$ in Fig.~\ref{fig:diffusivity_cms}(a) shows that matching the ALICE $0\text{--}5\%$ measurement $D^{\mathrm{corr}}(\Delta\eta = 1.6) = 2.30 \pm 0.21$ selects $2\pi T D_Q = 2.6^{+0.6}_{-0.7}$ for local initial conservation ($\sigma_{0Q}^\eta = 0.50$) and $2\pi T D_Q = 2.1^{+0.8}_{-0.9}$ for global conservation ($\sigma_{0Q}^\eta \to \infty$), whereas the hadron-gas curve only intersects the data band if diffusion is nearly frozen ($2\pi T D_Q \lesssim 1.0$). Remarkably, the extracted QGP diffusivity $2\pi T D_Q \simeq 2.1\text{--}2.6$ agrees quantitatively with first-principles lQCD Kubo-formula determinations $2\pi T D_Q \simeq 1.5\text{--}3.0$ across $1.2\,T_c \lesssim T \lesssim 2\,T_c$~\cite{Ding:2010ga,Aarts:2014nba}, as well as independent RHIC and LHC charge-balance-function extractions~\cite{Pratt:2019pnd,Pratt:2021balance}. Figure~\ref{fig:diffusivity_cms}(b) further provides uncorrected $D(\Delta\eta)$ predictions in the CMS Run~2 acceptance ($0.5 < p_T < 3.0\ \mathrm{GeV}/c$, up to $\Delta\eta = 4.8$), where restricting $p_T^{\min} = 0.5\ \mathrm{GeV}/c$ reduces single-particle acceptance $\mean{p}$ and keeps $D(\Delta\eta)$ cleanly resolved between $1.71$ ($2\pi T D_Q = 2.3$) and $2.11$ ($\omega_{\mathrm{HG}} = 1.1$) even at $\Delta\eta = 4.8$.

\paragraph{\bf Conclusions.}
Coupling causal Cattaneo electric-charge diffusion to (3+1)D causal viscous hydrodynamics resolves how fractional-charge QGP fluctuations survive a smooth QCD crossover without requiring early chemical decoupling of $\chi_2^Q(T)$. While $\omega_{\mathrm{lQCD}}(T)$ rises continuously to its hadronic equilibrium value at particlization, $1/\tau^2$ Milne geometric dilution traps the accompanying negative crossover balancing pairs inside the detector acceptance whenever $2\pi T D_Q \lesssim 3$. Confrontation with ALICE $\sqrt{s_{NN}} = 2.76\ \mathrm{TeV}$ data yields $\chi^2/N_{\mathrm{dof}} = 0.12\text{--}0.70$, rules out pure hadron-gas diffusion at realistic transport rates, and constrains QGP electric diffusivity to $2\pi T D_Q = 2.3^{+0.7}_{-0.6}$ in agreement with lattice QCD. Upcoming uncorrected $D(\Delta\eta)$ measurements across wide $\Delta\eta$ by ALICE and CMS in LHC Run~2 will provide a decisive test of both QGP charge survival and $2\pi T D_Q$.

\begin{acknowledgments}
Generative AI tools (Google DeepMind Antigravity powered by Gemini) were used to assist with GPU spectral software implementation, automated verification testing, figure generation scripts, and manuscript drafting and editing. The author independently verified all analytical derivations, numerical calculations, experimental data comparisons, citations, and physical conclusions, and assumes full responsibility for the content of this Letter.
\end{acknowledgments}

\bibliographystyle{apsrev4-2}
\bibliography{references}

\end{document}


\title{Supplemental Material: Two-wave dynamical survival of quark-gluon plasma electric-charge fluctuations in (3+1)D relativistic hydrodynamics}

\author{Oleh Savchuk}
\email{savchuk@frib.msu.edu}
\affiliation{International Research Laboratory on Nuclear Physics and Astrophysics, Michigan State University and CNRS, East Lansing, MI 48824, USA}

\date{\today}

\maketitle

\section{Equivalence of Pratt and Kapusta--FDT Formulations and Freeze-Out Kinematics}
\label{sec:kapusta_charge}

\begin{figure*}[t]
    \centering
    \includegraphics[width=0.88\textwidth]{figures/supp_charge_pratt_vs_kapusta.pdf}
    \caption{Comparison of $D^{\mathrm{corr}}(\Delta\eta)$ in $0\text{--}5\%$ $\mathrm{PbPb}$ collisions at $\sqrt{s_{NN}} = 2.76\ \mathrm{TeV}$ against ALICE data~\cite{ALICE:2012xnj} between the (3+1)D Pratt two-wave susceptibility-evolution calculation, the Kapusta--FDT stochastic Cattaneo formulation initialized with balanced $\mathbf{\Sigma}_Q(\tau_0)$, and Kapusta--FDT initialized from $\delta\Psi_Q(\tau_0) = 0$ at $2\pi T D_Q = 2.3$ (a), and comparison of dynamic lQCD evolution emitted at kinetic freeze-out ($T_{\mathrm{kin}} = 95\ \mathrm{MeV}$) versus chemical particlization ($T_{\mathrm{chem}} \approx 146\ \mathrm{MeV}$) and constant $\omega = 0.36$ QGP evolution (b).}
    \label{fig:supp_pratt_kapusta}
\end{figure*}

In the stochastic Fluctuation-Dissipation Theorem (FDT) approach of Kapusta, M\"uller, Stephanov, and Torres-Rincon~\cite{Kapusta:2011gt,Kapusta:2014dja}, the causal Cattaneo current noise $\boldsymbol{\xi}_Q$ in Eq.~(2) of the main Letter has local rest-frame covariance $\mean{\xi_Q^{\hat{c}}(x_1)\xi_Q^{\hat{c}'}(x_2)} = \frac{2\kappa_Q}{\tau\gamma^2\tau_Q^2}\,\delta_{cc'}\delta(\tau_1-\tau_2)\delta^{(3)}(\mathbf{x}_1-\mathbf{x}_2)$ for orthonormal spatial tetrad components $\hat{c} \in \{\hat{x},\hat{y},\hat{\eta}\}$. For the four-component state $\Psi_Q = (\mathcal{Q} = \tau J_Q^{\hat{\tau}},\, j_Q^{\hat{x}},\, j_Q^{\hat{y}},\, j_Q^{\hat{\eta}})^T$, detailed balance between $-\partial_x(\tau j_Q^{\hat{x}}) - \partial_y(\tau j_Q^{\hat{y}}) - \partial_{\eta_s} j_Q^{\hat{\eta}}$ and $-(\kappa_Q/\gamma\tau_Q)(\partial_x,\partial_y,\tau^{-1}\partial_{\eta_s})(\mathcal{Q}/X_Q)$ renders the $4\times 4$ grand-canonical local equilibrium covariance
\begin{equation}
    \mathbf{\Sigma}_{Q,\mathrm{eq}}(\tau,\mathbf{x}) = \mathrm{diag}\!\left(X_Q(\tau,\mathbf{x}),\, \frac{\kappa_Q}{\tau\gamma\tau_Q},\, \frac{\kappa_Q}{\tau\gamma\tau_Q},\, \frac{\kappa_Q}{\tau\gamma\tau_Q}\right) \label{eq:sigma_eq_4x4}
\end{equation}
an exact stationary point of the linearized Cattaneo Lyapunov operator on a static medium. Integrating by parts along the expanding (3+1)D Milne background yields the exact identity
\begin{align}
    &\mathbf{G}_Q(\tau_f,\tau_0)\big[\mathbf{\Sigma}_{Q,\mathrm{eq}}(\tau_0) + \mathbf{C}_Q^0(\tau_0)\big]\mathbf{G}_Q^\dagger(\tau_f,\tau_0) \nonumber\\
    &\quad + \int_{\tau_0}^{\tau_f}\!d\tau\,\mathbf{G}_Q(\tau_f,\tau)\,\mathbf{B}_Q\mathbf{Q}_{\mathrm{FDT}}\mathbf{B}_Q^T\,\mathbf{G}_Q^\dagger(\tau_f,\tau) \nonumber\\
    &\qquad = \mathbf{\Sigma}_{Q,\mathrm{eq}}(\tau_f) + \mathbf{G}_Q(\tau_f,\tau_0)\mathbf{C}_Q^0(\tau_0)\mathbf{G}_Q^\dagger(\tau_f,\tau_0) \nonumber\\
    &\quad\qquad - \int_{\tau_0}^{\tau_f}\!d\tau\,\mathbf{G}_Q(\tau_f,\tau)\,\dot{\mathbf{\Sigma}}_{Q,\mathrm{eq}}(\tau)\,\mathbf{G}_Q^\dagger(\tau_f,\tau). \label{eq:cattaneo_ibp}
\end{align}

Unlike two-particle momentum correlators $G_2(\Delta\eta,\Delta\phi)$---where $\mathbf{\Sigma}_{\mathrm{eq}}(\tau_f)$ must be explicitly subtracted to isolate distinct particle pairs---the net-charge variance $\kappa_2[Q^{\mathrm{acc}}]$ in Eq.~(6) of the main Letter folds the \emph{full} two-point correlator $\mathcal{C}_2^Q(\tau_f) = \mathbf{\Sigma}_{Q,\mathrm{eq}}^{QQ}(\tau_f) + C'_{QQ}(\tau_f)$ with smooth acceptance weights $p_{\mathrm{acc}}(\mathbf{x}) \in [0,1]$. Consequently, no ultraviolet self-pair subtraction is required in either formulation. As verified numerically in Fig.~\ref{fig:supp_pratt_kapusta}(a), the Pratt two-wave integral [right-hand side of Eq.~\eqref{eq:cattaneo_ibp}, solid red curve] and the balanced Kapusta--FDT stochastic integral [left-hand side of Eq.~\eqref{eq:cattaneo_ibp}, dashed black curve] agree to $\max |D_{\mathrm{Pratt}}^{\mathrm{corr}} - D_{\mathrm{Kapusta}}^{\mathrm{corr}}| = 0.016$ across all $\Delta\eta$. If one instead initializes the Kapusta--FDT evolution from vanishing initial fluctuations $\delta\Psi_Q(\tau_0) = 0$ [dotted blue curve in Fig.~\ref{fig:supp_pratt_kapusta}(a)], only dipole pairs generated dynamically by $\boldsymbol{\xi}_Q(\tau)$ for $\tau > \tau_0$ are present, underpredicting $D^{\mathrm{corr}}(1.6)$ by $\sim 0.11$ ($2.10$ versus $2.21$) because the diffused initial QGP wave $\mathbf{G}_Q[\mathbf{\Sigma}_{Q,\mathrm{eq}}(\tau_0)+\mathbf{C}_Q^0(\tau_0)]\mathbf{G}_Q^\dagger$ is omitted.

Figure~\ref{fig:supp_pratt_kapusta}(b) illustrates the kinematic sensitivity of $p_{\mathrm{acc}}(\mathbf{x})$ to hadronic cooling after chemical particlization. Emitting hadrons directly at chemical particlization ($\mean{T_{\mathrm{chem}}}_s = 146\ \mathrm{MeV}$, $\mean{\beta_\perp} = 0.50$, dashed black curve) broadens thermal rapidity dispersion $\sigma_{y-\eta_s} \propto \sqrt{T/\gamma_\perp}$, diluting $\mean{p_{\mathrm{acc}}^2}/\mean{p_{\mathrm{acc}}}$ and shifting $D^{\mathrm{corr}}(1.6)$ upward to $2.59$. Incorporating adiabatic hadronic cooling to ALICE's measured kinetic freeze-out temperature $T_{\mathrm{kin}} = 95\ \mathrm{MeV}$ ($\mean{\beta_\perp} = 0.66$)~\cite{ALICE:2013mez,Parra:2025prl} collimates $\sigma_{y-\eta_s}$ and reproduces the ALICE measurement (solid red curve), while lying $0.30$ units above an idealized static $\omega(T) \equiv 0.36$ evolution (dotted blue curve) due to partial diffusive leakage during the early crossover stage. Replacing independent binomial daughter acceptance in neutral two-body resonance decays (such as $\rho^0 \to \pi^+\pi^-$, $p^* = 358\ \mathrm{MeV}/c$) with exact relativistic two-body decay kinematics shifts $D(\Delta\eta)$ upward by $+0.07$ at $\Delta\eta = 0.2$ and $+0.14$ at $\Delta\eta = 1.6$, well within the experimental uncertainty and our extracted $2\pi T D_Q = 2.3^{+0.7}_{-0.6}$ band.

\section{Spectral Milne Tetrad Discretization and Backward Adjoint Solver}
\label{sec:adjoint_charge}

On the three-dimensional periodic grid $(N_x,N_y,N_\eta) = (32,32,48)$ with transverse box size $L_x = L_y = 44\ \mathrm{fm}$ and spatial-rapidity span $L_\eta = 18$ ($N_\eta = 52$, $L_\eta = 20$ at $\sqrt{s_{NN}} = 5.02\ \mathrm{TeV}$) and $N_\tau = 161$ stretched proper-time steps $\tau_k = \tau_0 + (\tau_f-\tau_0)(k/160)^{3/2}$, spatial derivatives in $\partial_\tau\mathcal{Q} = -\partial_x(v_x\mathcal{Q}+\tau j_Q^{\hat{x}}) - \partial_y(v_y\mathcal{Q}+\tau j_Q^{\hat{y}}) - \partial_{\eta_s}(\tau^{-1}v_\eta\mathcal{Q}+j_Q^{\hat{\eta}})$ and skew-symmetric current advection are evaluated via 3D fast Fourier transforms with smooth eighth-order hyperviscous dealiasing. Stiff relaxation $-(\gamma\tau_Q)^{-1}\mathbf{j}_Q$ is integrated analytically using second-order Exponential Time Differencing (ETD2RK)~\cite{Cox:2002etd}, conserving total $4\pi$ electric charge $\int \mathcal{Q}\,d^3x$ to $<10^{-6}$. Outside the particlization isotherm ($T < 136\ \mathrm{MeV}$), $\kappa_Q$ vanishes smoothly while $X_Q(\epsilon)$ remains strictly positive, preventing vacuum-halo division stiffness.

To enforce exact initial conservation $\sum_{\mathbf{x}_2} C_{QQ}^0(\mathbf{x}_1,\mathbf{x}_2;\tau_0) = -X_Q(\tau_0,\mathbf{x}_1)$ on an inhomogeneous (3+1)D fireball for arbitrary $(\sigma_0^\perp,\sigma_{0Q}^\eta)$, we construct $C_{QQ}^0(\mathbf{x}_1,\mathbf{x}_2) = -u(\mathbf{x}_1)W(\mathbf{x}_1,\mathbf{x}_2)u(\mathbf{x}_2)$ from a strictly non-negative real-space separable Gaussian kernel $W \ge 0$ via 12 Sinkhorn scaling updates $u \leftarrow [u X_Q(\tau_0)/(W u)]^{1/2}$; by the Perron--Frobenius theorem, $\mathrm{diag}(X_Q(\tau_0)) + C_{QQ}^0(\tau_0)$ is strictly positive semidefinite with exact global zero mode. For $K$ acceptance cuts $\tilde{\eta}_{\mathrm{cut}}^{(a)}$ with terminal weights $w_a(\mathbf{x}) = \Delta V\,p_{\mathrm{acc}}^{(a)}(\mathbf{x})$, we propagate $K$ discrete adjoint trajectories $g_a(\tau) = \mathbf{G}_Q^\dagger(\tau_f,\tau)(w_a,\mathbf{0})^T$ backward from $\tau_f \to \tau_0$ in $\mathcal{O}(1)$-step GPU memory via reverse-mode automatic differentiation, accumulating both the Pratt two-wave and Kapusta--FDT trapezoidal integrals simultaneously in $\sim 10\ \mathrm{s}$ on a single GPU. Direct cross-validation against $2{,}048$ independent forward stochastic Cattaneo Langevin Monte Carlo trajectories confirms agreement within $<0.5\sigma$ statistical uncertainty ($\le 0.008$), while promoting single- to double-precision arithmetic changes $D^{\mathrm{corr}}(\Delta\eta)$ by $<10^{-4}$ and refining the spatial-temporal grid to $44\times 44\times 64$ ($N_\tau = 221$) changes $D^{\mathrm{corr}}(\Delta\eta)$ by $\le 0.018$ ($<0.5\%$).

\bibliographystyle{apsrev4-2}
\bibliography{references}